\documentclass[letterpaper]{article}
\usepackage{aaai2027}

\nocopyright
\usepackage[hyphens]{url}
\usepackage{graphicx}
\AtBeginDocument{

}
\usepackage{natbib}
\usepackage{caption}
\usepackage{booktabs}
\usepackage{tikz}
\usetikzlibrary{arrows.meta,positioning,backgrounds,calc,shadows,shapes.geometric}
\usepackage{siunitx}

\newcommand{\ModelAlias}{codestral-latest}
\newcommand{\ModelVersion}{codestral-2508}
\newcommand{\FrameworkAgentsOffModel}{0}
\newcommand{\CorpusNSRCodestral}{1/54}

\newcommand{\CorpusNSRCodestralCI}{0.3--9.8}
\newcommand{\CorpusNSRCodestralNoAPI}{1/54}

\newcommand{\CorpusNSRCodestralNoJS}{1/53}

\newcommand{\CorpusNSRClaudeOne}{0/54}

\newcommand{\CorpusNSRClaudeOneCI}{0.0--6.6}
\newcommand{\CorpusNSRClaudeOneNoAPI}{0/54}

\newcommand{\CorpusNSRClaudeFive}{3/270}

\newcommand{\CorpusNSRClaudeFiveCI}{0.4--3.2}
\newcommand{\CorpusNSRClaudeFiveNoAPI}{2/269}

\newcommand{\CorpusNSRPiCodestral}{11/54}

\newcommand{\CorpusNSRPiCodestralCI}{11.8--32.9}
\newcommand{\CorpusNSRPiCodestralNoAPI}{11/54}

\newcommand{\CorpusNSRPiCodestralNoJS}{11/53}

\newcommand{\VisValidity}{143/150}

\newcommand{\VisValidityCI}{90.7--97.7}

\newcommand{\VisLegality}{82/150}

\newcommand{\VisLegalityCI}{46.7--62.4}

\newcommand{\VisLayout}{79/150}

\newcommand{\VisLayoutCI}{44.7--60.5}

\newcommand{\VisPiValidity}{140/150}

\newcommand{\VisPiValidityCI}{88.2--96.3}

\newcommand{\VisPiLegality}{81/150}

\newcommand{\VisPiLegalityCI}{46.0--61.8}

\newcommand{\VisPiLayout}{72/150}

\newcommand{\VisPiLayoutCI}{40.2--55.9}

\newcommand{\VisNoMplValidity}{143/143}

\newcommand{\VisNoMplValidityCI}{97.4--100.0}

\newcommand{\VisNoMplLegality}{82/143}

\newcommand{\VisNoMplLegalityCI}{49.1--65.2}

\newcommand{\VisNoMplLayout}{79/143}

\newcommand{\VisNoMplLayoutCI}{47.1--63.2}

\newcommand{\VisPiNoMplValidity}{140/149}

\newcommand{\VisPiNoMplValidityCI}{88.9--96.8}

\newcommand{\VisPiNoMplLegality}{81/149}

\newcommand{\VisPiNoMplLegalityCI}{46.4--62.2}

\newcommand{\VisPiNoMplLayout}{72/149}

\newcommand{\VisPiNoMplLayoutCI}{40.4--56.3}

\newcommand{\NonMatplotlibFramework}{7}
\newcommand{\NonMatplotlibPi}{1}
\newcommand{\VisScaffoldFramework}{0/150}
\newcommand{\VisScaffoldPi}{0/150}
\newcommand{\PlotlyFramework}{7}
\newcommand{\VisClassDLegality}{93/150}

\newcommand{\VisClassDLegalityCI}{54.0--69.4}
\newcommand{\VisClassDLayout}{79/150}

\newcommand{\VisClassDLayoutCI}{44.7--60.5}
\newcommand{\VisPiClassDLegality}{85/150}

\newcommand{\VisPiClassDLegalityCI}{48.7--64.3}
\newcommand{\VisPiClassDLayout}{72/150}

\newcommand{\VisPiClassDLayoutCI}{40.2--55.9}
\newcommand{\IllegalAmongValidFramework}{61/143}
\newcommand{\IllegalAmongValidPi}{59/140}
\newcommand{\McNemarDiscordantFw}{25}
\newcommand{\McNemarDiscordantPi}{24}
\newcommand{\McNemarP}{1.00}
\newcommand{\McNemarN}{150}
\newcommand{\McNemarClassDDiscordantFw}{24}
\newcommand{\McNemarClassDDiscordantPi}{16}
\newcommand{\McNemarClassDP}{0.27}

\newcommand{\RescoreCachesDeleted}{310}
\newcommand{\RescoreDifferences}{0}
\newcommand{\ExecMeanFramework}{1.16}

\newcommand{\FirstPassFramework}{135/150}

\newcommand{\ReliabilityRoundOneFramework}{149/150}

\newcommand{\ReliabilityRoundTwoShipped}{shipped}
\newcommand{\WallMeanFramework}{51.0}

\newcommand{\ListCostFramework}{1.71}

\newcommand{\UncachedCostFramework}{1.89}

\newcommand{\CacheReadFramework}{641{,}408}
\newcommand{\ExecMeanPiVisEval}{3.06}

\newcommand{\FirstPassPiVisEval}{14/150}

\newcommand{\WallMeanPiVisEval}{9.3}

\newcommand{\ListCostPiVisEval}{0.50}

\newcommand{\UncachedCostPiVisEval}{2.14}

\newcommand{\CacheReadPiVisEval}{6{,}061{,}184}
\newcommand{\ExecMeanPiCorpus}{3.37}

\newcommand{\FirstPassPiCorpus}{8/54}

\newcommand{\WallMeanPiCorpus}{12.2}

\newcommand{\UncachedCostPiCorpus}{0.73}

\newcommand{\InfraFailures}{0}

\newcommand{\BilledCostPairedBatches}{0.00}
\newcommand{\CorpusFrameworkCodestralRounds}{1: 49; 2: 4; 3: 1}
\newcommand{\CorpusFrameworkCodestralAttemptsMean}{2.30}

\newcommand{\CorpusFrameworkCodestralAttemptsMax}{17.00}

\newcommand{\CorpusFrameworkCodestralFirstPass}{38/54}
\newcommand{\CorpusFrameworkCodestralScaffold}{2/54}
\newcommand{\CorpusFrameworkCodestralLater}{5}
\newcommand{\CorpusFrameworkCodestralRecovered}{4}
\newcommand{\CorpusFrameworkClaudeOneRounds}{1: 48; 2: 5; 3: 1}
\newcommand{\CorpusFrameworkClaudeOneAttemptsMean}{1.81}

\newcommand{\CorpusFrameworkClaudeOneAttemptsMax}{12.00}

\newcommand{\CorpusFrameworkClaudeOneFirstPass}{50/54}
\newcommand{\CorpusFrameworkClaudeOneScaffold}{1/54}
\newcommand{\CorpusFrameworkClaudeOneLater}{6}
\newcommand{\CorpusFrameworkClaudeOneRecovered}{6}
\newcommand{\CorpusFrameworkClaudeFiveRounds}{1: 256; 2: 12; 3: 1; None: 1}
\newcommand{\CorpusFrameworkClaudeFiveAttemptsMean}{1.40}

\newcommand{\CorpusFrameworkClaudeFiveAttemptsMax}{12.00}

\newcommand{\CorpusFrameworkClaudeFiveFirstPass}{244/270}
\newcommand{\CorpusFrameworkClaudeFiveScaffold}{3/270}
\newcommand{\CorpusFrameworkClaudeFiveLater}{13}
\newcommand{\CorpusFrameworkClaudeFiveRecovered}{12}
\newcommand{\HardInputFile}{us-10m.json}
\newcommand{\DiagFrameworkA}{7}
\newcommand{\DiagFrameworkChartType}{1}
\newcommand{\DiagFrameworkChartTypeData}{10}
\newcommand{\DiagFrameworkChartTypeOrder}{3}
\newcommand{\DiagFrameworkData}{16}
\newcommand{\DiagFrameworkDeconstruction}{8}
\newcommand{\DiagFrameworkOrder}{12}
\newcommand{\DiagFrameworkD}{11}
\newcommand{\DiagPiA}{1}
\newcommand{\DiagPiChartType}{3}
\newcommand{\DiagPiChartTypeData}{15}
\newcommand{\DiagPiChartTypeOrder}{1}
\newcommand{\DiagPiData}{25}
\newcommand{\DiagPiOrder}{11}
\newcommand{\DiagPiD}{4}
\newcommand{\DiagPiInvalid}{8}
\newcommand{\DiagPiSyntax}{1}
\newcommand{\DiagCharts}{137}
\newcommand{\DiagFrameworkChartTypeSum}{14}
\newcommand{\DiagPiChartTypeSum}{19}
\newcommand{\DiagFrameworkOrderSum}{15}
\newcommand{\DiagPiOrderSum}{12}
\newcommand{\DiagFrameworkParsingSum}{26}
\newcommand{\DiagFrameworkDataSum}{26}
\newcommand{\DiagFrameworkTotal}{68}
\newcommand{\DiagPiParsingSum}{5}
\newcommand{\DiagPiDataSum}{40}
\newcommand{\DiagPiTotal}{69}
\newcommand{\CorpusSize}{54}
\newcommand{\VisSubsetSize}{150}
\newcommand{\VisSubsetChartTypes}{7}
\newcommand{\VisSubsetMinPerChart}{10}
\newcommand{\VisSubsetSeed}{20261017}
\newcommand{\PiMaxChartExec}{24}
\newcommand{\PiWallSeconds}{180}
\newcommand{\PiMaxCalls}{30}
\newcommand{\PiMaxTokens}{16{,}384}
\newcommand{\PiProviderRetries}{2}
\newcommand{\FrameworkCodegenMaxTokens}{16{,}384}
\newcommand{\PiVersion}{1.3.0}
\newcommand{\CorpusFrameworkCodestralSuccess}{52}
\newcommand{\CorpusFrameworkCodestralScaffoldShipped}{1}
\newcommand{\CorpusFrameworkCodestralFailure}{1}

\newcommand{\CorpusFrameworkClaudeOneSuccess}{53}
\newcommand{\CorpusFrameworkClaudeOneScaffoldShipped}{1}

\newcommand{\CorpusFrameworkClaudeFiveSuccess}{266}
\newcommand{\CorpusFrameworkClaudeFiveScaffoldShipped}{1}
\newcommand{\CorpusFrameworkClaudeFiveFailure}{2}
\newcommand{\CorpusFrameworkClaudeFiveRunFailed}{1}
\newcommand{\CorpusFrameworkClaudeFiveWithGoal}{269/270}
\newcommand{\CorpusFrameworkClaudeFiveExplore}{1}
\newcommand{\LidaReModel}{MiniMax 2.7}
\newcommand{\LidaReDatasets}{23}
\newcommand{\LidaReGoals}{115}
\newcommand{\LidaReVER}{22.6\%}
\newcommand{\LidaReParserShare}{80.8\%}
\newcommand{\LidaReExecVER}{4.3\%}
\newcommand{\CorpusTabularFiles}{47}
\newcommand{\CorpusNonTabularFiles}{7}
\newcommand{\TabularCodegenRuns}{328}

\newcommand{\CorpusFrameworkLaterTotal}{24}
\newcommand{\CorpusFrameworkRecoveredTotal}{22}
\newcommand{\ModelCallsMeanFrameworkVisEval}{20.31}
\newcommand{\ModelCallsMedianFrameworkVisEval}{20}
\newcommand{\ModelCallsMaxFrameworkVisEval}{28}
\newcommand{\ModelCallsMeanPiVisEval}{8.07}
\newcommand{\ModelCallsMedianPiVisEval}{6.5}
\newcommand{\ModelCallsMaxPiVisEval}{30}
\newcommand{\ModelCallsMeanPiCorpus}{7.46}
\newcommand{\ModelCallsMedianPiCorpus}{5}
\newcommand{\ModelCallsMaxPiCorpus}{30}
\newcommand{\PiCorpusFailTotal}{11}
\newcommand{\PiCorpusFailFlat}{6}
\newcommand{\PiCorpusFailTopoJSON}{3}
\newcommand{\PiCorpusFailNested}{1}
\newcommand{\PiCorpusFailGraph}{1}
\newcommand{\PiCorpusFailTypeError}{6}
\newcommand{\PiCorpusFailKeyError}{5}

\newcommand{\PiCorpusFailFinishedWord}{Nine}

\newcommand{\PiCorpusFailFinishedNoRunWord}{three}

\newcommand{\PiCorpusFailCallLimitWord}{two}

\title{Execution-Verified Multiagent Pipelines for Natural Language Visualization Code Generation}
\author{
Arian Yavari,
Christian Gagn\'{e},
Jiayi Hong
}
\affiliations{
Universit\'{e} Laval\\
Qu\'{e}bec, QC, Canada\\
arian.yavari.1@ulaval.ca,
Christian.Gagne@gel.ulaval.ca,
jiayi.hong@ift.ulaval.ca
}

\begin{document}

\maketitle

\begin{abstract}
Natural language visualization (NL2Vis) systems increasingly answer a request by generating chart code, yet generated code does not always run, and code that runs can still draw the wrong chart.
We present a multiagent NL2Vis framework that treats execution as a delivery contract: we return code only after it runs and produces a chart. The framework routes each request, infers its intent, grounds it in the data, plans and styles the chart, and generates code with an orchestrator and workers. Each worker's code passes a four-gate harness with typed repair, wrapped in a reliability loop that ends in a minimal verified scaffold.
To evaluate the framework, we compare it with a stock minimal coding agent on the same model, inputs, sandbox, image blocking, and delivery check, with fixed, logged limits on executions, calls, time, and output length. On VisEval, the framework delivers its first executed program on \FirstPassFramework{} items against \FirstPassPiVisEval{} for the baseline, with mean executions of \ExecMeanFramework{} against \ExecMeanPiVisEval, and legality is tied (\VisLegality{} against \VisPiLegality; McNemar $p = \McNemarP$).
On an unpaired \CorpusSize{}-file Vega corpus, it is non-shippable on \CorpusNSRCodestral{} against \CorpusNSRPiCodestral, and on \CorpusNSRClaudeOne{} with a second model; the reliability loop recovers \CorpusFrameworkRecoveredTotal{} of \CorpusFrameworkLaterTotal{} corpus runs that needed a later round.
These gains do not come from the fallback: the scaffold shipped on \VisScaffoldFramework{} VisEval items and on one run in each corpus batch.
Execution verification guarantees delivery, not correctness, which positions rendered-chart verification as the next stage.
\end{abstract}

\section{Introduction}
\label{sec:introduction}

Large language models and agentic tool use are reshaping visualization authoring: users can describe a chart in natural language and receive it, often along with an analysis of the data~\cite{shen2023nli2vis,dibia2023lida}.
Recent NL2Vis systems generate executable chart code as an intermediate representation, because code can be inspected, edited, and run again~\cite{dibia2023lida,ouyang2025nvagent}, while earlier toolkits such as NL4DV produce analytic specifications~\cite{narechania2021nl4dv}.
However, generating code can fail at delivery time: LIDA reports a visualization error rate for code that fails to compile under a single attempt~\cite{dibia2023lida}.
In our re-engineered LIDA~\cite{yavari2026lidareeng}, \LidaReVER{} of generated charts failed, most of them before the code ran.
Iterative agents such as MatPlotAgent~\cite{yang2024matplotagent} and CoDA~\cite{chen2026coda} reduce such failures by repairing code with execution and visual feedback, but they use execution as an indicator for improvement rather than a condition for delivery. This means that even after the repair is complete, the returned code may still not work. 

What makes the generated code to be considered complete is also a key issue for general-purpose coding agents. These agents now run inside harnesses: the prompts, tools, execution sandbox, and control loops that turn a model's output into actions and check the results~\cite{anthropic2024agents,yang2024sweagent}.
Their loops verify by execution (generate, run, read the error, and repair)~\cite{yao2023react,chen2024selfdebug,shinn2023reflexion} or refine an output from the model's own feedback~\cite{madaan2023selfrefine}.
Engineering reports from agent developers argue that harness design substantially affects what an agent achieves, and that agents asked to judge their own output tend to accept it~\cite{young2025harness,rajasekaran2026harness}.
Chart code exposes a gap in the success criterion these loops share.
A chart program can exit cleanly and still draw no figure, draw a figure in a library the request did not ask for, or show the wrong fields, aggregation, or order.
A harness for chart generation therefore has to be adapted to chart practice: it must require a chart artifact, ground the data before code is written, control the plotting library, and, ultimately, check the rendered chart against the request~\cite{yang2024matplotagent,li2025metal}.

This paper presents a multiagent NL2Vis framework built around an execution-verified delivery contract (Figure~\ref{fig:framework}).

The framework decomposes chart generation into stages with explicit contracts.
An intent router decides the flow for each request; grounding summarizes the data so that later stages refer only to fields that exist; a planner and a stylist decide what to draw and how it should look; and an orchestrator distributes code generation across workers.
Each worker runs inside a \emph{harness} that generates, checks, and repairs code through four ordered gates: the model's reply must be complete rather than cut off at the output-token limit (\emph{truncation}), contain a complete code payload that can be extracted (\emph{transport}), pass static checks as a chart program, such as syntax, artifact type, and existing data files (\emph{structure}), and run in a separate process and produce a chart (\emph{execution}); the first failing gate returns a typed failure code and repair feedback for the next attempt (detailed under Harness gates below).
A chart is delivered only when all four gates pass; no model inspects the rendered image at this stage.

When the execution fails again, an outer \emph{reliability loop} escalates through three changed strategies before falling back to a minimal verified scaffold.
We call a run \emph{shippable} when the delivered code has executed and produced a chart artifact; the \emph{non-shippable rate} is the share of runs that are not.
Execution verification is a delivery guarantee: every chart the framework returns has run and produced an artifact.
It does not guarantee that the chart answers the request, and measuring that gap is a central part of this study.

To assess the structure, we compare the framework with Pi~\PiVersion, a stock single-agent coding tool~\cite{earendil2026pi}. Under a parity protocol, both systems share the model, inputs, sandbox, image blocking, and delivery check; the framework runs unchanged, while Pi runs with fixed, logged limits on executions, calls, time, and output length. We ask three research questions.
\begin{itemize}
    \item \emph{\textbf{RQ1:}} Does the framework's structure deliver executable charts more reliably than a minimal coding agent under matched conditions?
    \item \emph{\textbf{RQ2:}} How much repair work does each system need, and at what cost in tokens and time?
    \item \emph{\textbf{RQ3:}} How often is an execution-verified chart still wrong, and how do the two systems' errors differ?
\end{itemize}
For RQ1 and RQ2 on the paired VisEval~\cite{chen2024viseval} task, our framework has its first-pass delivery of \FirstPassFramework{} against \FirstPassPiVisEval{} for the baseline, needs fewer executions (mean executions \ExecMeanFramework{} against \ExecMeanPiVisEval), and has similar validity (\VisValidity{} against \VisPiValidity), and takes lower uncached-equivalent token cost.
On the unpaired corpus, the framework is non-shippable on \CorpusNSRCodestral{} items against \CorpusNSRPiCodestral, and its reliability loop recovers \CorpusFrameworkRecoveredTotal{} of the \CorpusFrameworkLaterTotal{} runs that needed a later round.
For RQ3, correctness does not differ: legality is tied (\VisLegality{} against \VisPiLegality; McNemar $p = \McNemarP$), and about two in five executed charts are illegal for both systems.

This paper makes three contributions:
\begin{itemize}
\item \textbf{An execution-verified NL2Vis pipeline.} Chart code is delivered only after every worker passes ordered gates for truncation, transport, structure, and execution, and the reliability loop recovers runs that do not ship in round 1, ending in a minimal verified scaffold (Framework).
\item \textbf{A parity-controlled comparison.} With the model, inputs, sandbox, image blocking, and delivery check matched, the framework unchanged, and with fixed, logged limits on executions, calls, time, and output length, the framework leads on first-pass delivery, executions, validity, layout, and uncached-equivalent token cost on VisEval, and on unpaired corpus delivery (Experimental Setup and Results).
\item \textbf{A measured gap between delivery and correctness.} The reliability loop recovers most runs that miss round 1. Legality matches the baseline, and those illegal charts are what a rendered-chart gate must catch (Results and Discussion).
\end{itemize}

\section{Background and Related Work}
\label{sec:related}

\usetikzlibrary{arrows.meta,backgrounds,calc,shadows,shapes.geometric}
\definecolor{visNavy}{HTML}{28435A}
\definecolor{visTeal}{HTML}{2A7373}
\definecolor{visViolet}{HTML}{685A7C}
\definecolor{visAmber}{HTML}{A87420}
\definecolor{visGreen}{HTML}{3F7557}
\definecolor{visRed}{HTML}{9A5656}
\definecolor{visInk}{HTML}{24313B}
\definecolor{visPaper}{HTML}{F7F8F8}
\providecommand{\FwCard}[2]{{\bfseries #1}\\{\scriptsize #2\par}}
\providecommand{\FwShort}[1]{{\bfseries #1\par}}

\tikzset{
	fwcard/.style={
		draw=visInk, fill=white, line width=0.6pt, rounded corners=2pt, align=center, font=\scriptsize,
		inner xsep=1pt, inner ysep=1.2pt, minimum width=25.5mm, minimum height=9mm, text width=24mm,
		drop shadow={shadow xshift=0.25mm, shadow yshift=-0.25mm, opacity=0.16, fill=black}
	},
	fwroute/.style={fwcard, draw=visNavy, fill=visNavy!8},
	fwground/.style={fwcard, draw=visTeal, fill=visTeal!9},
	fwagent/.style={fwcard, draw=visViolet, fill=visViolet!9},
	fwgate/.style={fwcard, draw=visAmber, fill=visAmber!11},
	fwok/.style={fwcard, draw=visGreen, fill=visGreen!11},
	fwbad/.style={fwcard, draw=visRed, fill=visRed!8},
	fwdec/.style={
		draw=visNavy, fill=visNavy!8, line width=0.6pt, diamond, aspect=1.9, align=center, font=\scriptsize,
		inner sep=0pt, minimum width=22mm, minimum height=8.5mm, text width=19mm
	},
	fwdecamber/.style={fwdec, draw=visAmber, fill=visAmber!12},
	fwband/.style={draw=visInk!42, fill=visPaper, line width=0.5pt, rounded corners=3pt},
	fwlabel/.style={draw=none, fill=none, font=\scriptsize\bfseries, inner sep=0pt},
	fwedge/.style={font=\scriptsize, fill=visPaper, draw=none, inner xsep=1.2pt, inner ysep=0.6pt},
	fwflow/.style={-{Stealth[length=1.6mm,width=1.1mm]}, line width=0.65pt, draw=visInk},
	fwflowok/.style={-{Stealth[length=1.6mm,width=1.1mm]}, line width=0.75pt, draw=visGreen},
	fwflowbad/.style={-{Stealth[length=1.6mm,width=1.1mm]}, line width=0.75pt, draw=visRed},
	fwrepair/.style={-{Stealth[length=1.6mm,width=1.1mm]}, line width=0.7pt, draw=visRed, dashed},
	fwround/.style={-{Stealth[length=1.6mm,width=1.1mm]}, line width=0.7pt, draw=visAmber, dashed}
}

\begin{figure*}[t]
\centering
\begin{tikzpicture}[x=1.25cm, y=1cm]
	\path[use as bounding box] (-0.3,-11.6) rectangle (13.6,1.3);

	\begin{scope}[on background layer]
		\path[fwband, draw=visTeal!60] (-0.3,-3.95) rectangle (13.5,1.2);
		\path[fwband, draw=visViolet!55] (-0.3,-5.3) rectangle (13.5,-4.05);
		\path[fwband, draw=visViolet!55] (-0.3,-8.4) rectangle (13.5,-5.4);
		\path[fwband, draw=visAmber!70] (-0.3,-11.5) rectangle (13.5,-8.65);
	\end{scope}
	\node[fwlabel, text=visNavy, anchor=west] at (0.1,0.98) {Routing and grounding};
	\node[fwlabel, text=visViolet, anchor=west] at (0.1,-4.32) {Planning};
	\node[fwlabel, text=visViolet, anchor=west] at (2.05,-7.75) {Code generation and worker harness};
	\node[fwlabel, text=visAmber!75!visInk, anchor=east] at (13.3,-10.7) {Reliability loop};

	\node[fwroute] (req) at (0.95,0) {\FwCard{Request}{text and data files}};
	\node[fwdec] (edit) at (3.2,0) {\FwShort{Edit?}};
	\node[fwroute] (router) at (5.45,0) {\FwCard{Intent router}{four intents}};
	\node[fwroute] (ctx) at (7.7,0) {\FwCard{Context initialization}{files, libraries}};
	\node[fwroute] (restore) at (3.2,-1.45) {\FwCard{Restore context}{goal, plan, style}};
	\draw[fwflow] (req) -- (edit);
	\draw[fwflow] (edit) -- node[fwedge, above=0.5mm] {no} (router);
	\draw[fwflow] (edit) -- node[fwedge, right=0.5mm] {yes} (restore);
	\draw[fwflow] (router) -- (ctx);

	\draw[line width=0.65pt, draw=visInk] (ctx.east) -- (8.825,0) -- (8.825,-3.62);
	\node[fwagent] (chat) at (9.95,0) {\FwCard{Chat agent}{chat: no code}};
	\node[fwground] (lida) at (9.95,-1.45) {\FwCard{LIDA-style summary}{explore: no\\language model}};
	\node[fwground] (goal) at (12.2,-1.45) {\FwCard{Goal\\generator}{one goal}};
	\node[fwground] (probe) at (9.95,-2.9) {\FwCard{Custom probing}{with goal: run once}};
	\node[fwground] (meta) at (12.2,-2.9) {\FwCard{Metadata}{normalized record}};
	\draw[fwflow] (8.825,0) -- (chat);
	\draw[fwflow] (8.825,-1.45) -- (lida);
	\draw[fwflow] (8.825,-2.9) -- (probe);
	\draw[fwflow] (lida) -- (goal);
	\draw[fwflow] (goal) -- (meta);
	\draw[fwflow] (probe) -- (meta);

	\node[fwagent] (planner) at (12.2,-4.68) {\FwCard{Planner}{what to draw}};
	\node[fwagent] (stylist) at (9.95,-4.68) {\FwCard{Stylist}{how it looks}};
	\coordinate (joinplan) at (12.2,-3.62);
	\draw[line width=0.65pt, draw=visInk] (8.825,-3.62) -- node[fwedge, pos=0.45] {visualization} (joinplan);
	\draw[line width=0.65pt, draw=visInk] (meta.south) -- (joinplan);
	\draw[fwflow] (joinplan) -- (planner.north);
	\draw[fwflow] (planner) -- (stylist);
	\draw[fwflow] (stylist.west) -- node[fwedge, pos=0.5] {goal, plan, and style contracts} (0.95,-4.68) -- (0.95,-5.88);

	\node[fwagent] (orch) at (0.95,-6.35) {\FwCard{Orchestrator}{execution plan}};
	\node[fwagent] (workers) at (3.2,-6.35) {\FwCard{Workers $\times n$}{generate code}};
	\node[fwgate] (trunc) at (5.45,-6.35) {\FwCard{Truncation}{reply cut off?}};
	\node[fwgate] (transport) at (7.7,-6.35) {\FwCard{Transport}{extract code}};
	\node[fwgate] (struct) at (9.95,-6.35) {\FwCard{Structure}{static checks}};
	\node[fwgate] (exec) at (12.2,-6.35) {\FwCard{Execution}{runs; chart artifact}};
	\draw[fwflow] (orch) -- (workers);
	\draw[fwflow] (workers) -- (trunc);
	\draw[fwflow] (trunc) -- (transport);
	\draw[fwflow] (transport) -- (struct);
	\draw[fwflow] (struct) -- (exec);

	\node[fwdecamber] (pass) at (12.2,-7.75) {\FwShort{Pass?}};
	\node[fwagent] (synth) at (9.95,-7.75) {\FwCard{Synthesizer}{merge outputs}};
	\draw[fwflow] (exec) -- (pass);
	\draw[fwflowok] (pass) -- node[fwedge, above=0.5mm] {yes} (synth);
	\draw[fwrepair] (pass.east) -- (13.4,-7.75) -- (13.4,-5.62)
		-- node[fwedge, pos=0.5] {no: local repair with the failure code} (3.2,-5.62) -- (workers.north);

	\node[fwdecamber] (ship) at (9.95,-9.45) {\FwShort{Shippable?}};
	\node[fwok] (shipped) at (12.2,-9.45) {\FwCard{Shippable}{success}};
	\node[fwgate] (r1) at (7.7,-9.45) {\FwCard{R1 retry}{standard round}};
	\node[fwgate] (r2) at (5.45,-9.45) {\FwCard{R2 boosted fence}{fenced output}};
	\node[fwgate] (r3) at (3.2,-9.45) {\FwCard{R3 single-task plan}{simplified}};
	\node[fwgate] (scaffold) at (0.95,-9.45) {\FwCard{Minimal verified\\scaffold}{last resort}};
	\draw[fwflow] (synth) -- (ship);
	\draw[fwflowok] (ship) -- node[fwedge, above=0.5mm] {yes} (shipped);
	\draw[fwflowbad] (ship) -- node[fwedge, above=0.5mm] {no} (r1);
	\draw[fwflow] (r1) -- (r2);
	\draw[fwflow] (r2) -- (r3);
	\draw[fwflow] (r3) -- (scaffold);
	\draw[fwround] (5.45,-8.88) -- (5.45,-8.55)
		-- node[fwedge, pos=0.5] {each round reruns code generation} (1.55,-8.55) -- (1.55,-6.83);

	\node[fwdecamber] (checks) at (0.95,-10.7) {\FwShort{Checks pass?}};
	\node[fwbad] (nonship) at (5.45,-10.7) {\FwCard{Non-shippable}{failure}};
	\node[fwok] (scaffoldok) at (3.2,-10.7) {\FwCard{Scaffold shipped}{fallback\_success}};
	\draw[fwflow] (scaffold) -- (checks);
	\draw[fwflowbad] (checks.south) -- (0.95,-11.32) -- node[fwedge, pos=0.75] {no} (5.45,-11.32) -- (nonship.south);
	\draw[fwflowok] (checks) -- node[fwedge, above=0.5mm] {yes} (scaffoldok);

	\draw[fwround] (restore.west) -- (-0.18,-1.45) -- node[fwedge, pos=0.5, rotate=90] {seeded edit} (-0.18,-6.35) -- (orch.west);
\end{tikzpicture}
\caption{The framework.
An edit of an existing chart restores its context and goes straight to code generation; other requests are routed to one of four intents and grounded (dataset-explore without a language model, dataset-with-goal by a probing script run once).
After planning, each worker's code passes the gates in the order the code applies them; a failure returns to the worker with its failure code (dashed red).
A program that is not shippable runs rounds R1 to R3 (dashed amber) and then a minimal verified scaffold that must pass the same checks.
Green arrows are delivery.}
\label{fig:framework}
\end{figure*}
 
\subsection{NL2Vis pipelines and reported reliability}
NL2Vis systems map a natural language request to a chart specification or to executable code~\cite{shen2023nli2vis}.
NL4DV parses utterances into analytic specifications rendered as Vega-Lite~\cite{narechania2021nl4dv}, and LIDA uses language models to summarize data, propose goals, and generate grammar-agnostic chart code~\cite{dibia2023lida}.
Chat2VIS showed that prompting large language models (ChatGPT, Codex, and GPT-3) with a description of the data and the start of a plotting script yields Python visualization code end to end from natural language, including for underspecified or misspelled requests~\cite{maddigan2023chat2vis}; the code comes from a single generation, without a step that verifies or repairs it.
LIDA also introduced the visualization error rate, the share of generated charts whose code fails to compile, and reports 3.5\% on 57 Vega datasets with five goals each, one attempt per chart, at temperature~0~\cite{dibia2023lida}.
That figure describes LIDA's own configuration; because LIDA's design also includes evaluation and repair operators, it is neither a matched comparison nor a no-repair baseline.
Our re-engineered LIDA~\cite{yavari2026lidareeng}, run with \LidaReModel{} on \LidaReDatasets{} Vega files and \LidaReGoals{} goals, measured a visualization error rate of \LidaReVER; \LidaReParserShare{} of those failures were parsing and scaffolding failures, leaving \LidaReExecVER{} at the execution level.
It is context, not a matched baseline.
The metric nonetheless makes the central point explicit: generated chart code is useful only when it runs.
Our framework turns that point into a delivery condition: no code is returned until it has executed and produced a chart artifact, and failed attempts are repaired rather than counted.

\subsection{Agent harnesses and execution-feedback loops}
Tool-using agents interleave reasoning with actions and observations~\cite{yao2023react}, and code agents improve by executing their output and repairing it from the feedback~\cite{chen2024selfdebug,shinn2023reflexion} or by refining it from their own critique~\cite{madaan2023selfrefine}.
SWE-agent showed that the interface between agent and computer, meaning the tools, their feedback, and the environment, changes what the same model achieves~\cite{yang2024sweagent}, and practitioner reports describe the surrounding harness as a design object in its own right, covering context management, progress tracking, and verification across long tasks~\cite{anthropic2024agents,young2025harness,rajasekaran2026harness}.
These harnesses share a success criterion inherited from software engineering: the code runs, or its tests pass.
Our framework adapts that harness to chart generation with chart-specific gates (an artifact is required, data files must exist, output must be a chart program in the requested form) and a reliability loop whose last resort is a verified chart rather than an error.
The minimal coding agent in our comparison is a harness of the general kind: one agent with file and shell tools~\cite{earendil2026pi}.

\subsection{Design spaces and illustration agents}
Work on visualization design spaces decomposes chart authoring into decisions made before rendering.
Draco, VizML, and Voyager separate data constraints (which fields and aggregations are valid for a task), encodings (how data maps to marks and channels), and presentation (layout, labels, and styling)~\cite{moritz2019draco,hu2018vizml,wongsuphasawat2016voyager}.
PaperBanana automates academic illustration with retrieval, planning, rendering, and critique agents~\cite{zhu2026paperbanana}.
We adapt its split between content and style into a planner and a stylist that target executable Python and JavaScript chart code rather than raster figures.

\subsection{Agentic and multi-agent chart generation}
MatPlotAgent, nvAgent, and VisPath improve plotting through iterative or multi-path generation~\cite{yang2024matplotagent,ouyang2025nvagent,seo2025vispath}; MatPlotAgent and METAL add visual critique, in which a vision-language model compares the rendered chart with its target and returns feedback to the code generator~\cite{yang2024matplotagent,li2025metal}.
CoDA coordinates specialized agents for metadata analysis, planning, and collaborative repair~\cite{chen2026coda}, and Data Formulator and Data Formulator~2 support iterative data transformation with model assistance~\cite{wang2023dataformulator,wang2025dataformulator2}.
Dhanoa et al.\ study request routing and multi-turn clarification for dashboard onboarding~\cite{dhanoa2026heydashboard}; our intent router applies a similar routing step to chart code generation.
Our framework differs in where it places guarantees: a fail-closed harness with typed failure codes inside each worker, tiered outer repair, and a delivery contract that no chart leaves the pipeline before it has executed.
The visual critics above motivate the rendered-chart gate we propose as the next stage.

\subsection{Benchmarks and minimal coding agents}
VisEval scores generated charts for validity (the code runs and draws a chart), legality (chart type, data, and order match the query), and readability, the last through a vision-language judge~\cite{chen2024viseval}; we use its validity, legality, and layout checks and leave the judge off.
To ask what agentic structure adds, the reference point is a minimal coding agent rather than another visualization system, and a parity protocol isolates the framework's structure from the model it runs on.

\section{Framework}
\label{sec:framework}

The framework turns a request and its data files into chart code that has run.
Its first stages build compact contracts: the router decides which stages run, grounding summarizes the data and fixes the goal, and the planner and stylist decide what to draw and how it should look.
Code generation is the reliability core, because it decides whether anything is delivered.
The framework generates Python and JavaScript chart code on several model providers; this paper evaluates Python only.
Figure~\ref{fig:framework} shows the stages and how a run moves between them.

\subsection{Intent router and four flows}
\label{sec:flows}

Requests take different paths through the framework (Table~\ref{tab:flows}). Before routing, a rule-based classifier detects edits of an existing chart; an edit restores the earlier goal, plan, style, and data context and seeds code generation with the existing program, so an edit changes the existing chart instead of producing a new one.
Other requests go to the intent router, which assigns one of four intents so that each request runs only the stages it needs. An empty request with an uploaded tabular file is \emph{dataset-explore}, without a model call, because users often upload data without stating a goal. 
Any other request is classified by a language model: a chart request with a file is \emph{dataset-with-goal}, a chart request without one is \emph{visualization}, and requests that do not ask for a new chart are \emph{chat}.
A new run then passes a context-initialization stage that records the data files and the installed library versions, so generated code targets libraries that are present.

\begin{table}[ht]
\centering
\small
\begin{tabular}{@{}lp{0.66\linewidth}@{}}
\toprule
Intent & Stages after the router \\
\midrule
dataset-explore & context initialization $\rightarrow$ LIDA-style summary and one generated goal $\rightarrow$ metadata $\rightarrow$ planner $\rightarrow$ stylist $\rightarrow$ code generation \\
dataset-with-goal & context initialization $\rightarrow$ custom probing $\rightarrow$ metadata $\rightarrow$ planner $\rightarrow$ stylist $\rightarrow$ code generation \\
visualization & context initialization $\rightarrow$ planner $\rightarrow$ stylist $\rightarrow$ code generation \\
chat & context initialization $\rightarrow$ chat agent \\
\bottomrule
\end{tabular}
\caption{Pipeline stages by intent.
}
\label{tab:flows}
\end{table}

\subsection{Dataset grounding and planning}
\label{sec:grounding}

Grounding summarizes the data before any chart code is written, so that later stages refer to fields and values that exist.
On \emph{dataset-explore}, a LIDA-style summarizer builds a summary of the first data file (field names, types, statistics, and samples) without a language model, and a goal generator proposes one goal: a question, a visualization, and a rationale.
On \emph{dataset-with-goal}, the request is the goal, and custom probing has a worker write a metadata-extraction script for the file; the script is parsed and run once, and it is not repaired if it fails.
Custom probing can also be enabled for \emph{dataset-explore}, and both paths end in the same metadata record.

The planner and the stylist adapt PaperBanana's split between content and style~\cite{zhu2026paperbanana}.
The planner decides what to draw (chart type, encodings, and coding instructions), and the stylist decides how it looks (titles, labels, colors).
Execution checks replace PaperBanana's raster critique, and dataset metadata replaces web retrieval; every run in this paper uses this full planning path.

\subsection{Orchestrator-worker code generation}
\label{sec:codegen}

Contracts longer than fixed budgets are first compressed by a summarizing model call.
A \textbf{CodegenPipelineAdapter} receives them and chooses the target language.
An \textbf{OrchestratorAgent} decomposes the work into an execution plan of tasks, \textbf{WorkerCoder} agents implement the tasks concurrently in isolated contexts, and a \textbf{SynthesizerAgent} merges their outputs into one program.
Each worker owns a \textbf{CodegenHarness}, the loop that generates code, checks it, and repairs it until the code runs and produces a chart.
Decomposition keeps each context small, and a harness per worker catches and repairs a failure where it occurs.

\subsection{Harness gates}
\label{sec:gates}

Each candidate passes ordered gates, and the first failure records a typed failure code and returns feedback for the next attempt.
\textbf{Truncation} checks whether the reply was cut off at the output-token limit and, if so, asks the model to continue.
\textbf{Transport} extracts the code from a fenced block or a structured response and checks it is complete; repeated transport failures switch the worker to fenced output.
\textbf{Structure} checks the program statically: its shape as a chart program, the artifact type (for example, HTML where Python is expected), undefined names, syntax, and that the data files it reads exist.
\textbf{Execution} runs the program in a separate Python process with a time limit, in a folder with the data files, and captures Matplotlib and Plotly figures as the chart artifact; JavaScript gets a syntax check and, when a headless browser is available, a page load.
A final output check rejects runs with no chart artifact or empty output.
After an execution failure from the second attempt on, the repair prompt asks for a minimal fix rather than a rewrite.
Cheap checks come first, so a cut-off reply or a missing code block is caught before any code runs.
Delivery depends only on these gates; no model inspects the rendered chart.

\subsection{Reliability loop and minimal verified scaffold}
\label{sec:reliability}

When code generation still does not produce a shippable program, the reliability loop runs it again with a changed strategy: R1 is a standard retry; R2 raises the harness's retry budget, forces fenced output, and adds a summary of the earlier failure codes to the goal; R3 reduces the plan to a single task with a simplified plan and style.
If no round succeeds, the last resort is a minimal verified scaffold: a deterministic Plotly Express bar chart when the chosen $y$ column is numeric, otherwise a histogram on $x$, built from the data file or a tiny demo frame, that must pass the same execution and artifact checks.
The loop is bounded by rounds, total attempts, and wall-clock time, and each run ends as \texttt{success} (model-written code shipped), \texttt{fallback\_success} (the scaffold shipped), or \texttt{failure}.
Some failures are not fixed by repairing the same plan, and a simpler plan or a guaranteed chart can still deliver.
The runtime contract is therefore simple: chart code is shippable only after it has passed truncation, transport, structure, and execution, with a captured chart artifact, inside this loop.

\section{Experimental Setup}
\label{sec:protocol}

The setup answers RQ1 to RQ3 with a parity-controlled baseline, two tasks, and the metrics below.

\subsection{Baseline and parity}
\label{sec:parity}

Both systems share the same model, inputs, sandbox, image blocking, and delivery check.
The framework runs unchanged, with its own retries, rounds, attempts, scaffold, and budgets; it is never limited for the comparison.
Pi~\PiVersion~\cite{earendil2026pi} runs with fixed, logged limits on executions, calls, time, and output length: at most \PiMaxChartExec{} \texttt{chart.py} executions, \PiWallSeconds{} seconds, \PiMaxCalls{} calls, and \PiMaxTokens{} output tokens per call (the first two numbers match the framework's attempt and wall budgets; the call cap is a Pi-only safety stop).
An advantage Pi's design would give it, such as seeing the rendered chart, is removed, and any extra input it needs (file names, the output contract) never states the task.
Each system keeps its own prompts and loop, which is what is compared.
Table~\ref{tab:parity} lists the matched settings; request pacing kept both below the provider's rate limit, and its wait is excluded from all timings.

\begin{table}[ht]
\centering
\small
\begin{tabular}{@{}p{0.22\linewidth}p{0.72\linewidth}@{}}
\toprule
Setting & How it is matched \\
\midrule
Model & \ModelAlias, version \ModelVersion, on every call of both systems (\FrameworkAgentsOffModel{} framework agents on another model); temperature and thinking not sent \\
Output tokens & Pi's per-call limit \PiMaxTokens{} does not exceed the framework's code-generation limit \FrameworkCodegenMaxTokens \\
Budget & Framework unchanged (its own rounds, attempts, wall); Pi stops after \PiMaxChartExec{} \texttt{chart.py} executions, \PiWallSeconds{} seconds, or \PiMaxCalls{} calls \\
Retries & Provider retries only (\PiProviderRetries{} for Pi, the SDK default for the framework); a provider server error reruns a VisEval run; chart failures are never retried \\
Goal text & None on the corpus; the query plus ``Use matplotlib.'' on VisEval \\
Data and tools & The item's file only; no package installs; the same Python interpreter and libraries \\
Rendered chart & Neither system sees it; image content is blocked before any Pi request \\
Delivery & The framework's execution check, with a chart artifact required \\
\bottomrule
\end{tabular}
\caption{Parity settings for the \ModelAlias{} runs. Shared model, inputs, sandbox, image blocking, and delivery check; framework unchanged; caps on the baseline only. Infrastructure failures: \InfraFailures.}
\label{tab:parity}
\end{table}

\subsection{Tasks}
\label{sec:tasks}

The paired comparison uses \ModelAlias, version \ModelVersion~\cite{mistral2025codestral}, through the same provider for both systems.
\subsubsection{Corpus Task.}
Each of \CorpusSize{} Vega data files (\CorpusTabularFiles{} tabular files and \CorpusNonTabularFiles{} TopoJSON, GeoJSON, graph, or grid files) is given with an empty request, which the framework routes to dataset-explore; Pi gets the same file and no goal text.
This is the information the framework's corpus batches had.
\subsubsection{VisEval Task.}
We use \VisSubsetSize{} single-table instances and the first paraphrase of each query~\cite{chen2024viseval}, stratified by chart type (at least \VisSubsetMinPerChart{} for each of \VisSubsetChartTypes{} types) and proportional by hardness (seed \VisSubsetSeed).
Single-table instances match the framework's grounding, which summarizes the first data file.
Both systems get the query plus the instruction to use matplotlib, because VisEval parses Matplotlib output and passes the library to the system; the framework runs the dataset-with-goal flow.
\subsubsection{Corpus Batches.}
Three framework batches on the corpus are reported as run.
The one-goal \ModelAlias{} and \texttt{claude-sonnet-5} batches are dataset-explore with an empty request.
In the five-goal \texttt{claude-sonnet-5} batch, an evaluation script generated the goals with the framework's goal generator and sent each as the request, so \CorpusFrameworkClaudeFiveWithGoal{} runs went to dataset-with-goal with custom probing and \CorpusFrameworkClaudeFiveExplore{} to dataset-explore.
These batches are not paired with Pi; the Claude rows show the framework on a second model.
Their run records store the run status, the code-generation outcome, the final failure codes, the reliability round reached, attempt and regeneration counts, a first-pass flag, the strategies applied, and timestamps; they do not store code-generation tokens, so cost is reported for the paired runs only.
The framework emitted JavaScript on one corpus item, which shipped; Pi's output contract is Python, so Table~\ref{tab:corpus} also gives the rates without it.

\subsection{Metrics}
\label{sec:metrics}

A framework run is \emph{shippable} when its outcome is \texttt{success} or \texttt{fallback\_success}; a Pi run is shippable when its final \texttt{chart.py} passes the framework's execution check, through the same function and interpreter, and leaves a chart image.
A framework run ends in \texttt{failure} when the reliability loop stops without shippable code, and it is \texttt{failed} when the run itself stops on a provider or API error before delivery.
The \emph{non-shippable rate} is the share of items that are not shippable; it is a delivery rate, not LIDA's visualization error rate and not a VisEval score, and runs ending in a provider error are counted, with the rate without them also given.
On VisEval, \emph{validity} means the code runs and draws a chart VisEval can read, \emph{legality} that chart type, data, and any requested order match the query, and \emph{layout} that a legal chart has no overflow or overlapping text.
The readability judge is off, and scores come from per-item records rather than VisEval's aggregate function, which scores failed generations as passes and judge errors as zero.
On the paired runs, an item is \emph{first-pass} when it is shippable with one execution, so the first chart program that ran is the one delivered. The corpus batches use their stored first-pass field, which is a different definition.
For the framework, executions count code-generation harness attempts, including attempts stopped by a gate before execution; data-probing runs are not counted. For Pi, they count \texttt{chart.py} runs.
Rates carry Wilson 95\% intervals.
VisEval legality is paired by item and compared with an exact two-sided McNemar test in which a missing legality counts as not legal; the corpus comparison is not paired and is not tested.
Cost is priced at the provider's list price, where cache reads cost less than other input; the uncached-equivalent cost prices cache reads at the input rate, and the billed cost is what was charged.
The framework, its prompts, the evaluation scripts, the item lists, and the run records are available at \url{https://github.com/arian47/execution-verified-multiagent-nl2vis}.

\section{Results}
\label{sec:results}

\subsection{RQ1: Delivery reliability}
\label{sec:res-corpus}

Table~\ref{tab:corpus} gives the non-shippable rates; the like-for-like comparison is the two \ModelAlias{} rows.
The framework is non-shippable on \CorpusNSRCodestral{} items against \CorpusNSRPiCodestral{} for the baseline; the comparison is not paired, because those framework batches and the baseline were not collected in one session.
The Claude rows show the framework on a second model; without the provider overload, the five-goal rate is \CorpusNSRClaudeFiveNoAPI.
By outcome, the \ModelAlias{} batch has \CorpusFrameworkCodestralSuccess{} \texttt{success}, \CorpusFrameworkCodestralScaffoldShipped{} \texttt{fallback\_success}, and \CorpusFrameworkCodestralFailure{} \texttt{failure}; the one-goal Claude batch has \CorpusFrameworkClaudeOneSuccess{} \texttt{success} and \CorpusFrameworkClaudeOneScaffoldShipped{} \texttt{fallback\_success}; and the five-goal Claude batch has \CorpusFrameworkClaudeFiveSuccess{} \texttt{success}, \CorpusFrameworkClaudeFiveScaffoldShipped{} \texttt{fallback\_success}, \CorpusFrameworkClaudeFiveFailure{} \texttt{failure}, and \CorpusFrameworkClaudeFiveRunFailed{} \texttt{failed}.
Every \texttt{failure} is on \HardInputFile, a topology file the reliability loop did not recover (RQ2), and the \texttt{failed} run is a provider overload on budgets.json that ended before code generation.
All \TabularCodegenRuns{} runs on tabular files that reached code generation shipped.
All \PiCorpusFailTotal{} non-shippable baseline runs on the corpus were on JSON files (\PiCorpusFailFlat{} flat lists of records, \PiCorpusFailTopoJSON{} TopoJSON files, \PiCorpusFailNested{} nested JSON file and \PiCorpusFailGraph{} graph file) and ended with an error raised when the code accessed a field or structure the file did not contain (\PiCorpusFailTypeError{} TypeError, \PiCorpusFailKeyError{} KeyError).
\PiCorpusFailFinishedWord{} runs stopped with the failing chart, \PiCorpusFailFinishedNoRunWord{} of them without running \texttt{chart.py}, and \PiCorpusFailCallLimitWord{} reached the call limit.

\begin{table}[tbp]
\begin{center}
\centering
{\small
\setlength{\tabcolsep}{1mm}
\begin{tabular}{@{}>{\raggedright\arraybackslash}p{30mm}rrr@{}}
\toprule
Batch & Raw & Wilson & No API error \\
\midrule
Framework, Codestral, one goal & \CorpusNSRCodestral{} & \CorpusNSRCodestralCI{} & \CorpusNSRCodestralNoAPI{} \\
Framework, Claude, one goal & \CorpusNSRClaudeOne{} & \CorpusNSRClaudeOneCI{} & \CorpusNSRClaudeOneNoAPI{} \\
Framework, Claude, five goals & \CorpusNSRClaudeFive{} & \CorpusNSRClaudeFiveCI{} & \CorpusNSRClaudeFiveNoAPI{} \\
Baseline, Codestral, one goal & \CorpusNSRPiCodestral{} & \CorpusNSRPiCodestralCI{} & \CorpusNSRPiCodestralNoAPI{} \\
\bottomrule
\end{tabular}
}
\captionof{table}{Non-shippable rate on the corpus; not a VisEval rate. Wilson 95\% intervals in percent. The like-for-like comparison is the two Codestral rows; the Claude rows are the framework on a second model. The corpus comparison is unpaired. Without the one JavaScript item (us-employment.csv, which shipped), the rates are \CorpusNSRCodestralNoJS{} for the framework with Codestral and \CorpusNSRPiCodestralNoJS{} for the baseline.}
\label{tab:corpus}
\end{center}
 \end{table}

On VisEval (Table~\ref{tab:viseval}) the framework's validity is \VisValidity{} against \VisPiValidity.
Delivered VisEval charts are model-written: the scaffold shipped on \VisScaffoldFramework{} framework items and \VisScaffoldPi{} baseline items.
Its validity failures are exactly its \NonMatplotlibFramework{} Plotly charts (middle block).

\begin{table}[t]
\begin{center}
\centering
{\small
\setlength{\tabcolsep}{1mm}
\begin{tabular}{@{}lrrrr@{}}
\toprule
& \multicolumn{2}{c}{Framework} & \multicolumn{2}{c}{Pi} \\
Metric & Rate & Wilson & Rate & Wilson \\
\midrule
\multicolumn{5}{@{}l}{\textit{Primary}} \\
Validity & \VisValidity{} & \VisValidityCI{} & \VisPiValidity{} & \VisPiValidityCI{} \\
Legality & \VisLegality{} & \VisLegalityCI{} & \VisPiLegality{} & \VisPiLegalityCI{} \\
Layout & \VisLayout{} & \VisLayoutCI{} & \VisPiLayout{} & \VisPiLayoutCI{} \\
\midrule
\multicolumn{5}{@{}l}{\textit{Excluding non-Matplotlib output (\NonMatplotlibFramework{}{} framework, \NonMatplotlibPi{}{} Pi)}} \\
Validity & \VisNoMplValidity{} & \VisNoMplValidityCI{} & \VisPiNoMplValidity{} & \VisPiNoMplValidityCI{} \\
Legality & \VisNoMplLegality{} & \VisNoMplLegalityCI{} & \VisPiNoMplLegality{} & \VisPiNoMplLegalityCI{} \\
Layout & \VisNoMplLayout{} & \VisNoMplLayoutCI{} & \VisPiNoMplLayout{} & \VisPiNoMplLayoutCI{} \\
\midrule
\multicolumn{5}{@{}>{\raggedright\arraybackslash}p{68mm}@{}}{\textit{Decoration failures (class d) counted as legal; layout not rescored}} \\
Legality & \VisClassDLegality{} & \VisClassDLegalityCI{} & \VisPiClassDLegality{} & \VisPiClassDLegalityCI{} \\
Layout & \VisClassDLayout{} & \VisClassDLayoutCI{} & \VisPiClassDLayout{} & \VisPiClassDLayoutCI{} \\
\bottomrule
\end{tabular}
}
\captionof{table}{VisEval validity, legality, and layout. Wilson columns are 95\% intervals, in percent. The middle block drops non-Matplotlib output. The last block counts decoration failures as legal and does not rerun layout.}
\label{tab:viseval}
\end{center}
 \end{table}

\subsection{RQ2: Repair and cost}
\label{sec:res-repair}

On VisEval the framework finishes in round~1 on \ReliabilityRoundOneFramework{} items; the one item that reached round~2 \ReliabilityRoundTwoShipped.
Its first chart program is the one delivered on \FirstPassFramework{} items, against \FirstPassPiVisEval{} for the baseline (\FirstPassPiCorpus{} on the corpus), with mean executions of \ExecMeanFramework{} against \ExecMeanPiVisEval{} (Table~\ref{tab:repair}).
The framework repairs inside its harness, while the baseline reruns \texttt{chart.py}.
On VisEval, the framework made \ModelCallsMeanFrameworkVisEval{} model calls per item on average (median \ModelCallsMedianFrameworkVisEval{}, maximum \ModelCallsMaxFrameworkVisEval{}), against \ModelCallsMeanPiVisEval{} (median \ModelCallsMedianPiVisEval{}, maximum \ModelCallsMaxPiVisEval{}) for the baseline; on the corpus, the baseline made \ModelCallsMeanPiCorpus{} (median \ModelCallsMedianPiCorpus{}, maximum \ModelCallsMaxPiCorpus{}).

\begin{table}[tbp]
\begin{center}
\centering
{\small
\setlength{\tabcolsep}{1mm}
\begin{tabular}{@{}lrrrr@{}}
\toprule
Batch & Executions & First pass & Uncached & Wall time (s) \\
\midrule
Framework & \ExecMeanFramework{} & \FirstPassFramework{} & \UncachedCostFramework{} & \WallMeanFramework{} \\
Pi VisEval & \ExecMeanPiVisEval{} & \FirstPassPiVisEval{} & \UncachedCostPiVisEval{} & \WallMeanPiVisEval{} \\
Pi corpus & \ExecMeanPiCorpus{} & \FirstPassPiCorpus{} & \UncachedCostPiCorpus{} & \WallMeanPiCorpus{} \\
\bottomrule
\end{tabular}
}
\captionof{table}{Repair and cost. Executions and wall time are means per item. First pass means shippable on one execution. Uncached is the batch cost in dollars with cache-read tokens priced at the input rate; billed cost was \BilledCostPairedBatches{} dollars on the free tier.}
\label{tab:repair}
\end{center}
 \end{table}

The corpus batches show the outer loop at work (Table~\ref{tab:corpus-rounds}).
Of the runs that needed a later round, it recovered \CorpusFrameworkCodestralRecovered{} of \CorpusFrameworkCodestralLater{} on \ModelAlias, \CorpusFrameworkClaudeOneRecovered{} of \CorpusFrameworkClaudeOneLater{} on Claude with one goal, and \CorpusFrameworkClaudeFiveRecovered{} of \CorpusFrameworkClaudeFiveLater{} with five goals.
Every unrecovered run is \HardInputFile: on \ModelAlias{} and one five-goal Claude run a later round ran without success, and on the other the time budget ended the loop during round~1.

\begin{table*}[t]
\centering
\small
\begin{tabular}{@{}lccc@{}}
\toprule
 & \ModelAlias, one goal & Claude, one goal & Claude, five goals \\
\midrule
Rounds (count of runs) & \CorpusFrameworkCodestralRounds & \CorpusFrameworkClaudeOneRounds & \CorpusFrameworkClaudeFiveRounds \\
First pass (stored field) & \CorpusFrameworkCodestralFirstPass & \CorpusFrameworkClaudeOneFirstPass & \CorpusFrameworkClaudeFiveFirstPass \\
Recovered after round 1 & \CorpusFrameworkCodestralRecovered{} of \CorpusFrameworkCodestralLater & \CorpusFrameworkClaudeOneRecovered{} of \CorpusFrameworkClaudeOneLater & \CorpusFrameworkClaudeFiveRecovered{} of \CorpusFrameworkClaudeFiveLater \\
Scaffold reached & \CorpusFrameworkCodestralScaffold & \CorpusFrameworkClaudeOneScaffold & \CorpusFrameworkClaudeFiveScaffold \\
Scaffold shipped & \CorpusFrameworkCodestralScaffoldShipped & \CorpusFrameworkClaudeOneScaffoldShipped & \CorpusFrameworkClaudeFiveScaffoldShipped \\
Attempts, mean (maximum) & \CorpusFrameworkCodestralAttemptsMean{} (\CorpusFrameworkCodestralAttemptsMax) & \CorpusFrameworkClaudeOneAttemptsMean{} (\CorpusFrameworkClaudeOneAttemptsMax) & \CorpusFrameworkClaudeFiveAttemptsMean{} (\CorpusFrameworkClaudeFiveAttemptsMax) \\
\bottomrule
\end{tabular}
\caption{Repair in the framework corpus batches.
Rounds list how many runs ended in each reliability round; ``None'' is the run that ended in a provider overload.
First pass is the batches' stored field, not the first-pass definition used for the VisEval and baseline runs.}
\label{tab:corpus-rounds}
\end{table*}

The Codestral runs used the provider's free tier, so the billed cost is \$\BilledCostPairedBatches.
The baseline's lower list price (\$\ListCostPiVisEval{} against \$\ListCostFramework) is provider prompt caching: it read \CacheReadPiVisEval{} cached tokens, priced below normal input, against \CacheReadFramework{} for the framework.
Pricing those reads at the input rate gives the uncached-equivalent cost, which is lower for the framework: \$\UncachedCostFramework{} against \$\UncachedCostPiVisEval{} for the baseline.
The framework is slower (\WallMeanFramework{} against \WallMeanPiVisEval{} seconds per item); the cost claim rests on tokens.

\subsection{RQ3: Correctness beyond execution}
\label{sec:analysis}

Legality is comparable, \VisLegality{} against \VisPiLegality: \McNemarDiscordantFw{} items are legal only for the framework and \McNemarDiscordantPi{} only for the baseline (exact two-sided $p = \McNemarP$, $n = \McNemarN$).
The framework leads on layout, \VisLayout{} against \VisPiLayout.
The last block of Table~\ref{tab:viseval} is a measurement check, not a main result: counting charts that become legal once decoration is removed (below) gives legality \VisClassDLegality{} against \VisPiClassDLegality, with \McNemarClassDDiscordantFw{} against \McNemarClassDDiscordantPi{} discordant items ($p = \McNemarClassDP$); layout was not rerun.

Execution verification does not make a chart correct.
Among the charts that executed, \IllegalAmongValidFramework{} framework charts and \IllegalAmongValidPi{} baseline charts are illegal, about two in five for each system.
To see what kind of mistake each system makes, we ran an automatic diagnosis on every chart that is illegal or invalid: \DiagCharts{} charts, \DiagFrameworkTotal{} from the framework and \DiagPiTotal{} from the baseline.
The diagnosis removes decoration (titles, value labels, annotations, grid lines, and color styling), re-renders the chart, and scores it again.
A chart that becomes legal is class~d, a decoration effect on the scorer.
Non-Matplotlib output is class~a.
Every other chart is labeled by the VisEval check that still fails.
These classes are automatic; they are not manual judgments of the charts.

The framework's \DiagFrameworkTotal{} charts divide into \DiagFrameworkA{} non-Matplotlib (class~a), \DiagFrameworkD{} class~d, \DiagFrameworkDeconstruction{} that the scorer could not deconstruct, \DiagFrameworkData{} failing data, \DiagFrameworkChartTypeData{} failing chart type and data, \DiagFrameworkChartType{} failing chart type, \DiagFrameworkChartTypeOrder{} failing chart type and order, and \DiagFrameworkOrder{} failing order.
The baseline's \DiagPiTotal{} charts divide into \DiagPiA{} class~a, \DiagPiD{} class~d, \DiagPiData{} failing data, \DiagPiChartTypeData{} failing chart type and data, \DiagPiChartType{} failing chart type, \DiagPiChartTypeOrder{} failing chart type and order, \DiagPiOrder{} failing order, \DiagPiInvalid{} that did not run, and \DiagPiSyntax{} with a syntax error.
The two systems fail differently.
The baseline more often draws the wrong data, with \DiagPiDataSum{} charts failing the data check against \DiagFrameworkDataSum{} for the framework, and more often the wrong chart type, \DiagPiChartTypeSum{} against \DiagFrameworkChartTypeSum.
The framework's failures more often involve output the scorer could not parse and sort order.
\DiagFrameworkParsingSum{} framework charts are Plotly output, unparseable by the scorer, or legal once decoration is removed, against \DiagPiParsingSum{} for the baseline, and \DiagFrameworkOrderSum{} framework charts fail the order check, against \DiagPiOrderSum.
The Plotly charts appear although the request asked for Matplotlib: the framework's code generation can still switch libraries, and VisEval scores those charts as invalid. In all \PlotlyFramework{} cases, the planner specified Matplotlib and the worker's first harness attempt used Plotly.

\begin{figure}[t]
\centering
{\small Find the name and account balance of the customer whose name includes the letter ``a''. Show a pie chart.}\\[0.35em]
\begin{minipage}[t]{0.48\linewidth}
\centering
\includegraphics[width=\linewidth,height=1.85in,keepaspectratio]{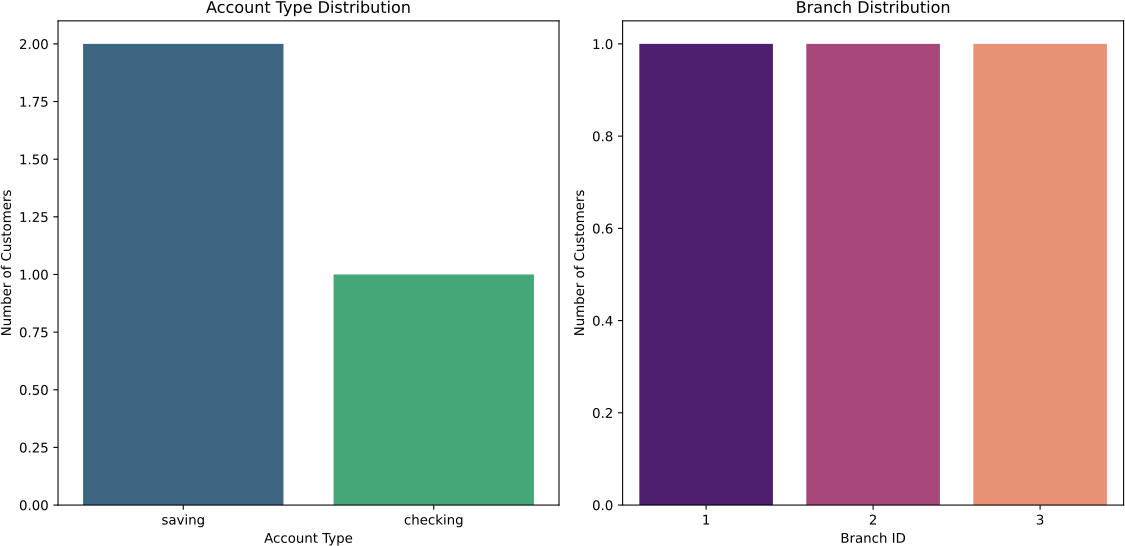}\\[0.15em]
{\small Framework}
\end{minipage}\hfill
\begin{minipage}[t]{0.48\linewidth}
\centering
\includegraphics[width=\linewidth,height=1.85in,keepaspectratio]{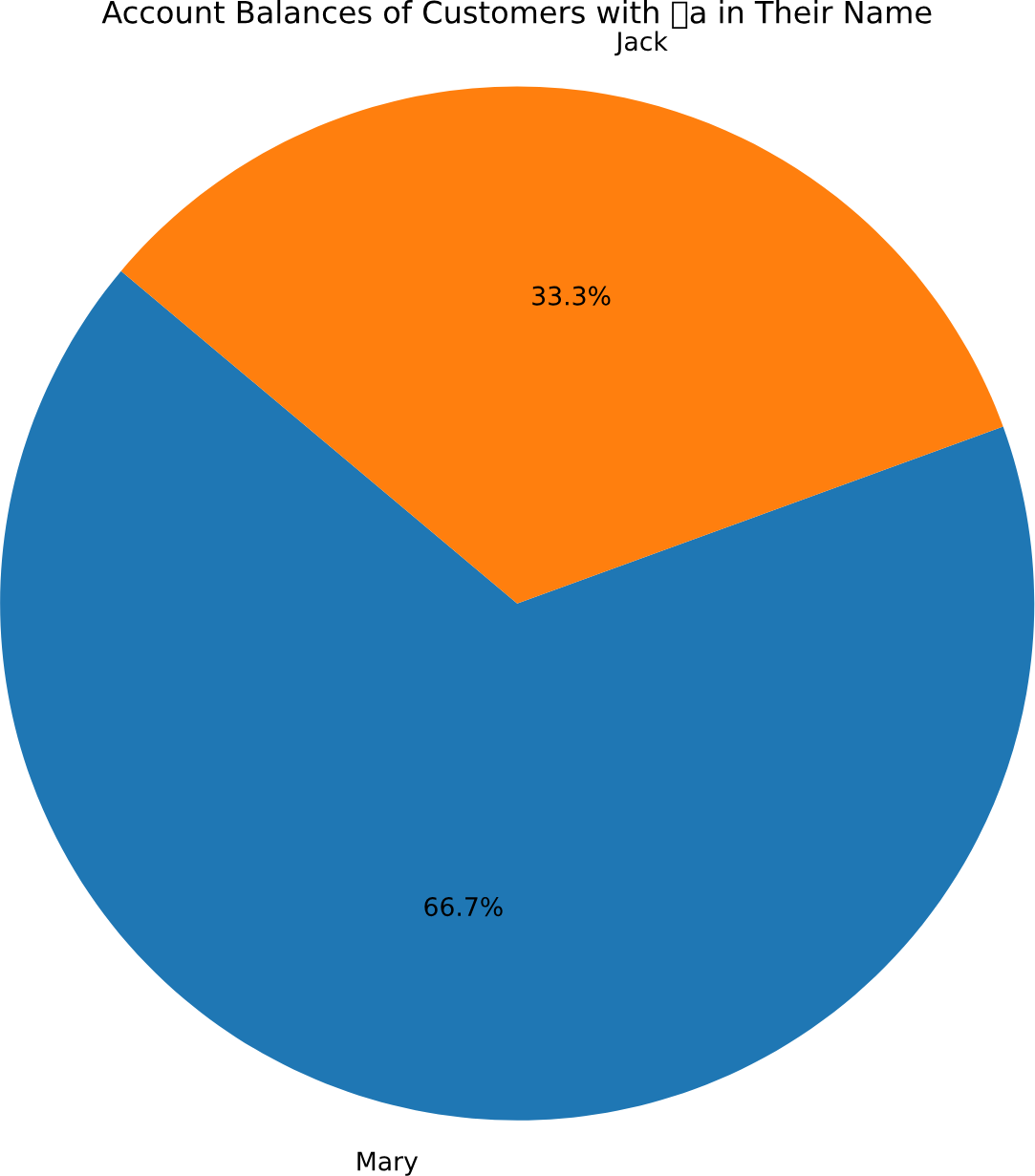}\\[0.15em]
{\small Pi}
\end{minipage}
\caption{A discordant VisEval item, query above the charts.
The request asked for one pie chart of names and balances.
The framework drew two bar charts instead of the requested pie chart; the failing check is deconstruction (dual axes).
Pi's chart passes every check.
The framework is legal on \McNemarDiscordantFw{} discordant items and the baseline on \McNemarDiscordantPi, so this example is not typical.}
\label{fig:examples}
\end{figure}

Figure~\ref{fig:examples} shows a discordant item where the framework failed.
The query asked for a pie chart of names and balances, and the framework drew two bar charts; the failing check is deconstruction.
For this item, the planner, the stylist, and the orchestrator all specified a pie chart; a worker in reliability round 2 produced the two bar charts, which then shipped. An execution check cannot see code that runs but departs from its plan.
Across all items, the automatic diagnosis does not yet separate failures that start in the planner or stylist contract from workers that deviate from a valid plan.
The baseline's typical failure is different: in another item the query asked for race names, and the baseline drew years, which fails the data check.

The scores are not an artifact of VisEval's result cache.
All \RescoreCachesDeleted{} cached VisEval results were deleted and every chart was scored again, with \RescoreDifferences{} differences.
The remaining errors are semantic for both systems: the chart runs, but it does not show what was asked.

\section{Discussion}
\label{sec:discussion}

General coding agents and their harnesses typically verify by execution or tests, while chart pipelines also fail earlier, when complete code has to be extracted from the reply: that step, which the framework's transport and truncation gates check, accounts for \LidaReParserShare{} of the failures in our re-engineered LIDA~\cite{yavari2026lidareeng}.
The framework's advantages in corpus delivery, first-pass delivery, executions, and outer-loop recovery (RQ1 and RQ2) are the ones its chart-specific structure targets.
Isolated workers forgo provider prefix-cache reuse and raise wall time (\WallMeanFramework{} against \WallMeanPiVisEval{} seconds per VisEval item) in exchange for first-pass reliability; cache-aware orchestration is future work.
Yet about two in five executed charts are illegal for both systems, so running is not the same as answering.
Five adaptations follow for harnesses that produce charts.

\subsubsection{Chart Artifact as Delivery Condition.}
A chart exists only when the run produces one, not when the script exits cleanly; the framework's execution gate requires the artifact before delivery, while Pi's loop has no such check, and \DiagPiInvalid{} baseline charts did not run when scored.
\subsubsection{Grounding before Code Generation.}
The framework summarizes the fields and values before any code exists, which is consistent with the baseline more often drawing the wrong data (\DiagPiDataSum{} charts against \DiagFrameworkDataSum).
\subsubsection{Requested Library as a Checked Constraint.}
Even when asked for Matplotlib, the framework emitted \PlotlyFramework{} Plotly charts, all of its validity failures.
A harness for chart code should treat the requested library as a constraint it checks, not as a hint.
\subsubsection{Decoration Effects on Scoring.}
Titles, value labels, and styling can make a correct chart unreadable to an automatic scorer: \DiagFrameworkD{} framework charts and \DiagPiD{} baseline charts become legal once decoration is removed.
\subsubsection{Semantic Failures after Execution.}
These are the failures that remain once a chart runs: wrong data, wrong chart type (\DiagFrameworkChartTypeSum{} framework and \DiagPiChartTypeSum{} baseline charts), and ignored sort order (\DiagFrameworkOrderSum{} and \DiagPiOrderSum).
No gate in either system looks at them, because none looks at the rendered chart.

\section{Threats to Validity}
\label{sec:threats}

\subsubsection{Construct Validity.}
Legality is VisEval's automatic check of chart type, data, and order, not a human judgment; the measurement check shows that decoration can change it, and the readability judge was off.
The non-shippable rate measures delivery, not whether the chart answers the request.
\subsubsection{Internal Validity.}
The corpus comparison is not paired: the framework corpus batches and the baseline were not collected in one session, so it is not tested.
Pi's caps and the parity choices, such as blocking image input, shape the baseline's results; the caps bound the baseline only, and none states the task.
The comparison is system-level: it does not isolate each repair level or each stage.
Each system ran once per item, and temperature was not sent, so both systems used the provider's default sampling.
\subsubsection{External Validity.}
The paired comparison uses one model, \ModelAlias{} (\ModelVersion); the Claude rows show the framework on a second model but have no baseline counterpart.
The evaluation covers Python only, although the framework also generates JavaScript, and the VisEval subset has \VisSubsetSize{} single-table instances with one paraphrase each, which leaves multi-table queries untested.
The study makes no claim about users.

\section{Conclusion and Future Work}
\label{sec:conclusion}

We presented a multiagent NL2Vis framework that delivers chart code only after it has run, through ordered harness gates in each worker and an outer reliability loop that ends in a minimal verified scaffold.
Against a minimal coding agent on the same model, inputs, sandbox, image blocking, and delivery check, with the framework unchanged and with fixed, logged limits on executions, calls, time, and output length, the framework leads on VisEval first-pass delivery and executions, on validity and layout, and on uncached-equivalent token cost, and it delivers more reliably on the unpaired corpus.
Delivered charts are model-written (\VisScaffoldFramework{} VisEval scaffolds; the scaffold shipped one run in each corpus batch).
Legality is tied for both systems, so execution verification is a delivery guarantee rather than a correctness guarantee.

The next stage adds a gate that looks at the chart.
A vision-language model would check the rendered chart against the user's request and against chart acceptance criteria: chart type, data, sort order, layout, and readability.
The framework's staged design has a place for it, after the execution gate has captured the artifact and before a program counts as shippable; its failures would return typed codes to the worker's repair loop, like the other gates.
The evaluation will then extend to a second model under the same parity protocol, the readability judge, larger and multi-table VisEval subsets, and human judgment of the discordant charts.
Isolating components is a follow-up study: a fixed harness across models, so that gates, the reliability loop, and planning can be measured apart from the full system.

Further out, the framework's typed failure codes and per-run records are the kind of input that Self-Harness mines from execution traces to improve a harness~\cite{zhang2026selfharness} and that Meta-Harness searches over to optimize harness code~\cite{lee2026metaharness}, so chart harnesses could improve themselves.
Packaged as a Pi extension, the gates and the reliability loop would carry the chart-specific harness into a general coding agent.

\bibliography{refs}

\end{document}